\documentclass[preprint]{ptephy_v2}
\preprintnumber{YITP-26-192, RIKEN-iTHEMS-Report-26}

\usepackage{hyperref}
\usepackage[utf8]{inputenc}
\usepackage{amsmath}
\usepackage{amssymb}
\usepackage{mathrsfs}
\usepackage{graphicx}
\usepackage{bbold}
\usepackage{comment}
\usepackage[dvipsnames]{xcolor}
\usepackage{braket}
\usepackage{bm,bbm}
\usepackage{physics}
\usepackage{tikz}
\usepackage{mathtools}
\usepackage{simplewick}

\newcommand\beq{ \begin{eqnarray} }
\newcommand\eeq{ \end{eqnarray} }

\begin{document}

\title{Finite temperature effect on gluon screening masses and propagators in finite-density QC$_2$D}

\author[1,2]{Kei Iida}
\author[3,4]{Etsuko Itou}
\author[5]{Daiki Suenaga}
\author[6]{Hideo Suganuma}
\author[6]{Kei Tohme}
\affil[1]{Department of Liberal Arts, The Open University of Japan, Chiba 261-8586, Japan}
\affil[2]{RIKEN Nishina Center, RIKEN, Wako, Saitama 351-0198, Japan}
\affil[3]{Yukawa Institute for Theoretical Physics, Kyoto University, Kyoto 606-8502, Japan}
\affil[4]{RIKEN Center for Interdisciplinary Theoretical and Mathematical Sciences (iTHEMS), RIKEN, Wako, Saitama 351-0198, Japan}
\affil[5]{Kobayashi-Maskawa Institute for the Origin of Particles and the Universe, Nagoya University, Nagoya 464-8602, Japan}
\affil[6]{Department of Physics, Kyoto University, Kyoto 606-8502, Japan}

\begin{abstract}
We investigate the chemical potential ($\mu_q$) dependence of the gluon propagators and the gluon screening masses in two-color QCD (QC$_2$D) using lattice simulations.
Two previous lattice studies on this topic, using different lattice actions, reported conflicting results: one concluded that the screening masses are almost independent of $\mu_q$, whereas the other reported that the electric screening mass increases with $\mu_q$.
To investigate this discrepancy, we systematically calculate the gluon propagators in the Landau gauge in the range $0 \le \mu_q/M_\pi \le 1.2$ at three temperatures, $T\simeq39$, $103$ and $124$~MeV, using a single lattice action.
We find that the magnetic screening mass is insensitive to $\mu_q$ and depends only weakly on $T$.
In contrast, the electric screening mass is independent of $\mu_q$ at the lowest temperature, while it clearly increases with $\mu_q$ at the two higher temperatures.
Combining our findings with the subsequent developments in the literature, we conclude that the discrepancy originates from a finite-temperature effect.
Indeed, the boundary between the two behaviors appears to be located around the deconfinement temperature at high density, $T_d\simeq100$~MeV.
This suggests that the increase of the electric screening mass can be a useful probe of confinement and deconfinement even in the high-density regime.
\end{abstract}

\subjectindex{B01, B03}

\maketitle

\section{Introduction}
\label{sec:intro}
Quantum chromodynamics (QCD) at finite temperature and baryon density is expected to exhibit a rich phase structure and various phenomena in low-energy physics~\cite{Fukushima:2010bq}.
At zero density, lattice QCD, as a first-principles calculation, has established the finite-temperature phase transition.
In particular, the confinement-deconfinement transition is characterized by gluonic quantities such as the Polyakov loop and the screening masses.
On the other hand, in the finite-density regime, such a first-principles calculation is still difficult because of the notorious sign problem~\cite{Nagata:2021ugx}.
In this situation, two-color QCD (QC$_2$D)~\cite{Nakamura:1984uz, Hands:1999md, Kogut:2000ek} and three-color QCD at finite isospin chemical potential~\cite{Son_2001}, which are free from the sign problem, have been studied as laboratories of dense QCD.
Indeed, the lattice simulations for these dense QCD-like theories have recently found a signal that the speed of sound exceeds the conformal bound~\cite{Cherman:2009tw, Hohler:2009tv}, $c_s^2/c^2 = 1/3$, at low temperature and high density (QC$_2$D~\cite{Iida:2022hyy, Iida:2024irv, Hands:2024nkx} and isospin QCD~\cite{Brandt:2022hwy, Abbott:2023coj, Abbott:2024vhj}).
These new findings have drastically changed the conventional picture of dense QCD-like theories and would open the possibility of similar phenomena even in the dense three-color QCD.

Motivated by these lattice results, analytic studies based on effective theories and effective models of dense QC$_2$D have also been active recently, in order to clarify the mechanism of the new phenomena at finite density.
For instance, the peak structure of the sound velocity has been studied in Refs.~\cite{Kojo:2021hqh, Kawaguchi:2024iaw,Pasqualotto:2025kpo}.
To understand its origin from the hadronic side, the hadron mass spectrum~\cite{Suenaga:2022uqn, Suenaga:2023xwa, Sakai:2025hrj} and the topological susceptibility~\cite{Kawaguchi:2023olk, Sakai:2025hrj} have been investigated by the linear sigma model (for more detail, please see Ref.~\cite{Suenaga:2025sln} as a review and references therein).
Beyond the mean-field level, the functional renormalization group has been applied to the same model. As a result, the order of the chiral phase transition and the fate of the axial anomaly at finite temperature and density have been examined~\cite{Fejos:2025nvd, Fejos:2025oxi, Fejos:2026tyd}.
On the other hand, from the quark side, the stiffening of the equation of state and the onset of hyperons have been explained by the quark saturation in the quarkyonic picture~\cite{Tajima:2024qzj, Nagatsuka:2025ijc, Tajima:2026ukj}.
These effective approaches, together with the Dyson--Schwinger equation~\cite{Contant:2019lwf} and chiral perturbation theory~\cite{Adhikari:2018kzh}, also predict phenomena which have not been evaluated on the lattice yet, such as the topological properties of superfluid vortices~\cite{Nitta:2026sts, Nitta:2026deq}.

On the lattice side, recent studies of QC$_2$D have accumulated detailed results on the phase diagram~\cite{Kogut:2001na, Hands:2006ve, Cotter:2012mb, Braguta:2016cpw, Bornyakov:2017txe, Iida:2019rah, Boz:2019enj, Astrakhantsev:2020tdl, Begun:2022bxj, Iida:2024irv, Kudrov:2025bis}, the hadron spectrum~\cite{Muroya:2002ry, Hands:2007uc, Wilhelm:2019fvp, Murakami:2022lmq, Iida:2026dmw}, the hadron-hadron potential~\cite{Murakami:2023ejc}, transport and response quantities~\cite{Buividovich:2020dks, Buividovich:2021fsa, Buividovich:2020gnl, Buividovich:2026zfp}, the topology~\cite{Hands:2011hd, Iida:2019rah}, and the structure of the gluon fields~\cite{Boz:2018crd, Bornyakov:2019jfz, Bornyakov:2020kyz, Astrakhantsev:2020tdl, Ishiguro:2021yxr, Hasan:2026ggs}.
Among them, the phase diagram is the most relevant to the present work.
Several independent groups have consistently confirmed that the superfluid phase, where the diquark condensate has a nonzero expectation value ($\langle qq \rangle \neq 0$), appears at $\mu_q \simeq M_\pi/2$~\cite{Kogut:2001na, Hands:2006ve, Cotter:2012mb, Braguta:2016cpw, Iida:2019rah, Boz:2019enj, Astrakhantsev:2020tdl, Iida:2024irv}.
Furthermore, it is becoming a consensus that confinement remains at low temperature even in the high-density region~\cite{Iida:2019rah, Boz:2019enj, Begun:2022bxj, Ishiguro:2021yxr, Kudrov:2025bis} (see Ref.~\cite{Itou:2025vcy} for a review).
At the same time, the $\mu_q$-dependence of the diquark condensate and the quark number density in this region is close to the free-quark picture~\cite{Iida:2019rah, Iida:2024irv}.
Namely, quarks look free, but gluons are still confined.
Such a state has recently been called quarkyonic matter in Refs.~\cite{McLerran:2018hbz, Kojo:2021ugu, Fujimoto:2023mzy, Kojo:2026zfk, Fujikura:2026znj}.
Note that confinement in the high-density region is considered as a specific feature of QC$_2$D (and also isospin QCD).
In real three-color QCD, the diquark condensate at high density, e.g., in the color-flavor-locked phase~\cite{Alford:2007xm}, is not color-singlet, so that the gluons can be screened by the condensate through the color Meissner effect.
In contrast, the condensate is color-singlet in QC$_2$D and isospin QCD, so that it does not screen the gluons~\cite{Son:2000xc, Son_2001}.
Therefore, confinement can persist even in the high-density region.

In this paper, we focus on the gluon propagator, which is one of the most fundamental quantities in the gluon sector.
We take the Landau gauge for the gluon propagator because it preserves global color, Lorentz and BRST symmetries \cite{Becchi:1975nq, Tyutin:1975qk, Kugo:1979gm},  
and because it is most frequently used in analytic and lattice frameworks of QCD 
\cite{Mandula:1987rh, Zwanziger:2001kw, Dudal:2008sp, Aguilar:2008xm, Iritani:2009mp, Tokutake:2025qha}.
Since gluons are responsible for the non-Abelian dynamics underlying confinement, their propagator reflects how the medium responds to color charges.
Thanks to the transversality in the Landau gauge, the propagator can be decomposed into the color-electric (longitudinal) and color-magnetic (transverse) components even at finite temperature and density.
The corresponding electric and magnetic screening masses are defined from their values at zero momentum~\cite{Kapusta:2007xjq, Cucchieri:2007ta}.
In the perturbative regime of the deconfined phase, the electric screening mass is given by the Debye mass, which is proportional to $gT$ at high temperature and to $g\mu_q$ at high density.
The static magnetic screening does not appear at leading order in such an analysis.
However, it is known that the pure Yang--Mills theory at $T < T_c$ shows nonperturbative behaviors different from the perturbative ones.
Namely, the electric screening mass decreases with temperature in the confined phase~\cite{Cucchieri:2007ta, Cucchieri:2010rqt, Silva:2013maa}.
Therefore, the gluon propagator is closely related to the presence or absence of confinement mentioned above.

In fact, there are lattice calculations of the gluon propagator in dense QC$_2$D by two groups so far.
The first one reported that the screening masses are almost independent of $\mu_q$ at $T\simeq44$~MeV~\cite{Boz:2018crd}.
The other one found that the electric screening mass increases with $\mu_q$, and pointed out that their results do not agree with those of the first group~\cite{Bornyakov:2019jfz, Bornyakov:2020kyz}.
However, the origin of this discrepancy has not been clarified yet.

On the other hand, there is a series of analyses based on the massive Yang--Mills theory as the effective-model studies directly corresponding to these lattice calculations~\cite{Suenaga:2019jjv, Kojo:2021knn, Kurebayashi:2025fcw}.
At zero temperature, the color-singlet diquark condensate suppresses both the electric and magnetic screening at scales below the diquark gap, so that the propagators are insensitive to $\mu_q$~\cite{Suenaga:2019jjv}.
At finite temperature, thermal quarks unbound from the condensate generate the electric screening, but the screening develops too fast compared to the lattice results if they are treated as quasi-quarks~\cite{Kojo:2021knn}.
This excessive screening is resolved by the suppression of thermal quarks through the Polyakov loop in the confined phase~\cite{Kurebayashi:2025fcw}.
Therefore, these model studies suggest that the $\mu_q$ dependence of the electric screening mass is sensitive to the temperature and the presence or absence of confinement.

Taking into account the suggestion from the model studies above, we consider that the difference in temperature is the key.
However, the lattice setups of the two previous studies differ also in the lattice action, so that a direct comparison between them is not straightforward.
In this work, we systematically investigate the $\mu_q$ dependence of the gluon propagators and the screening masses in the range $0 \le \mu_q/M_\pi \le 1.2$ at three temperatures, $N_\tau=32$, $12$ and $10$ ($T\simeq39$, $103$ and $124$~MeV), using a single lattice action.
As a result, we find that both screening masses are independent of $\mu_q$ at the lowest temperature, while the electric screening mass increases with $\mu_q$ at the two higher temperatures.
Namely, the discrepancy between the two previous studies can be understood as a finite-temperature effect.
Furthermore, the boundary between the two behaviors is related to the deconfinement temperature at high density, $T_d\simeq100$~MeV, which has been suggested by recent lattice studies~\cite{Boz:2019enj, Begun:2022bxj, Kudrov:2025bis}.

The paper is organized as follows.
In Sec.~\ref{sec:gluon}, we review the gluon propagator and the magnetic and electric screening masses on the lattice. We also describe the Landau gauge fixing procedure and the Fourier transformation used in our analysis.
Section~\ref{sec:lat_setup} summarizes the lattice formulation and the simulation parameters.
The numerical results for the $\mu_q$ dependence of the gluon screening masses and propagators at three temperatures are shown in Sec.~\ref{sec:results}.
Section~\ref{sec:discussion} is devoted to the summary and the discussion, including the comparison with the previous lattice studies and the relation to the deconfinement at high density.

\section{Gluon propagator on the lattice}
\label{sec:gluon}

\subsection{Gluon propagator and screening masses}
\label{subsec:propagator}

Let us start with the definition of the quantities we measure.
In this work, we use the Euclidean notation with $\mu=0,1,2,3$, where $\mu=0$ denotes the temporal direction and $i=1,2,3$ the spatial ones.
In the momentum space, the gluon propagator is defined as
\begin{align}
    \label{eq:gluon_prop}
    D^{ab}_{\mu\nu}(p) \equiv \langle \tilde{A}^a_\mu(p) \tilde{A}^b_\nu(-p) \rangle ,
\end{align}
where $\tilde{A}^a_\mu(p)$ is the Fourier component of the gluon field $A^a_\mu(x)$.
At finite $T$ and $\mu_q$, the $O(4)$ symmetry of the Euclidean theory is broken down to $O(3)$.
Following Ref.~\cite{Kapusta:2007xjq}, we decompose it as
\begin{align}
    \label{eq:gluon_prop_decomp}
    D^{ab}_{\mu\nu}(p) &= \delta^{ab} \left[ P^T_{\mu\nu}D_T(p_0, \vec{p}) + P^L_{\mu\nu}D_L(p_0, \vec{p}) \right], \\
    \label{eq:proj_spatial}
    P^T_{00} &= P^T_{0i} = 0, \quad
    P^T_{ij} =  \delta_{ij} - \frac{p_i p_j}{\vec{p}^{\,2}}, \\
    \label{eq:proj_temporal}
    P^L_{\mu\nu} &= \left( \delta_{\mu \nu} - \frac{p_\mu p_\nu}{p^2}  \right)-P^T_{\mu \nu},
\end{align}
where $P^T_{\mu\nu}$ and $P^L_{\mu\nu}$ are the projection operators onto the spatially transverse and longitudinal components, respectively.
The two scalar functions, $D_T(p_0,\vec{p})$ and $D_L(p_0,\vec{p})$, are referred to as the transverse (magnetic) and longitudinal (electric) propagators, which reflect the nonperturbative dynamics of the gluon in medium.

In this work, we focus on the zero Matsubara frequency, $p_0=0$, which is relevant to the static screening.
Then, the projection becomes simple; the transverse and longitudinal propagators are given by the spatial and temporal components of the gluon field, respectively~\cite{Cucchieri:2007ta},
\begin{align}
    \label{eq:DT_soft}
    D_T(0, \vec{p}) &= 
        \frac{1}{(d-2)N_g}  
        \left\langle 
            \sum_{i=1}^3 \tilde{A}^a_i(0, \vec{p}) \tilde{A}^a_i(0, -\vec{p}) \right\rangle ,  \\
    \label{eq:DL_soft}
    D_L(0, \vec{p}) & = 
        \frac{1}{N_g} 
        \left\langle \tilde{A}^a_0(0, \vec{p}) \tilde{A}^a_0(0, -\vec{p}) \right\rangle ,
\end{align}
where $d=4$ is the spacetime dimension and $N_g=N_c^2-1=3$ is the number of gluons.
Note that at $\vec{p}=0$ all three spatial components are transverse, and hence the prefactor in Eq.~\eqref{eq:DT_soft} is replaced by $1/[(d-1)N_g]$.

The gluon screening masses for the transverse and longitudinal components are defined by the inverse square root of the propagators at zero momentum,
\begin{align}
    \label{eq:screening_mass_TL}
    M_{T/L} \equiv \frac{1}{\sqrt{D_{T/L}(0,\vec{0})}} .
\end{align}
We call $M_T$ and $M_L$ the magnetic and electric screening masses, respectively.
Note that the gluon field is not renormalized in this work, though the absolute values of $M_{T/L}$ depend on the normalization of $A_\mu$.
Therefore, we here focus on their $T$ and $\mu_q$ dependence at fixed lattice parameters.

The gluon propagator is a gauge-dependent quantity, so that a gauge must be fixed before measuring it.
In this work, we take the Landau gauge, where the propagator satisfies the four-dimensional transversality, $p_\mu D^{ab}_{\mu\nu}(p)=0$.
Namely, it consists of only the two components, $D_T$ and $D_L$.
The previous lattice studies of dense QC$_2$D~\cite{Boz:2018crd, Bornyakov:2020kyz} also adopted the same gauge.
The implementation of the Landau gauge on the lattice is explained in the next subsection.

\subsection{Landau gauge fixing and Fourier transformation}
\label{subsec:LGF}

In the continuum Euclidean theory, the Landau gauge condition reads
\begin{equation}
 \partial_{\mu}A_{\mu}(x)=0.
 \label{eq:continuum-landau-gauge}
\end{equation}
On the lattice, the Landau gauge is realized by maximizing the gauge-fixing functional
\begin{align}
    R_{\mathrm{L}}[U]
    \equiv
    \sum_{s} \sum_{\mu}
    \mathrm{Re}\,\mathrm{Tr}\, U_{\mu}(s)\label{eq:LGF_lat}
\end{align}
with respect to gauge transformations, $U_\mu(s) \to U^{\Omega}_\mu(s)=\Omega(s)U_\mu(s)\Omega^{\dagger}(s+\hat{\mu})$ with $\Omega(s)\in\mathrm{SU}(2)$.
Here, $U_\mu(s)=\exp[iaA_\mu(s)]$ is the link variable at a site $s$, where $a$ denotes the lattice spacing, and $A_\mu(s)=A_\mu^b(s)\tau^b$ with the Pauli matrices $\tau^b$.
Note that the bare gauge coupling $g$ is absorbed into the gauge field $A_\mu$ in this work.

To see that this maximization corresponds to Eq.~\eqref{eq:continuum-landau-gauge}, let us consider an infinitesimal gauge transformation at a single site $s$, namely, $\Omega(s)=e^{ia\omega}$ and $\Omega(s')=1$ for $s'\neq s$, where $\omega$ is an infinitesimal $\mathfrak{su}(2)$-valued parameter.
The variation of the functional, $\delta R_L \equiv R_{\mathrm{L}}[U^{\Omega}] - R_{\mathrm{L}}[U]$, is then calculated as
\begin{align}
\delta R_L &= {\rm Re\,Tr}\left[\left(e^{ia\omega}-1\right)\sum_\mu\left\{U_\mu(s)+U_\mu^\dagger(s-\hat\mu)\right\}\right] \nonumber\\
&= -a^3\,{\rm Re\,Tr}\left[\omega\sum_\mu\partial_\mu^B A_\mu(s)\right]+O(a^4), \label{eq:delta_R}
\end{align}
where $\partial^B_\mu$ denotes the backward derivative, $a\partial^B_\mu A_\mu(s) \equiv A_{\mu}(s) - A_{\mu}(s-\hat{\mu})$, and we have used $\mathrm{Tr}\,\omega=0$.
At the maximum of $R_{\mathrm{L}}[U]$, $\delta R_L=0$ must hold for arbitrary $\omega$, which leads to $\partial^B_\mu A_\mu(s)=0$ at leading order in $a$.
Therefore, the maximization of the functional~\eqref{eq:LGF_lat} is the lattice counterpart of the Landau gauge condition~\eqref{eq:continuum-landau-gauge}.

After the Landau gauge fixing, we directly extract the gauge field $A_\mu(s)$ from the link variable through the parametrization in QC$_2$D,
\begin{align}
    U_\mu(s) &= \cos\theta_\mu(s) + i\tau^b\hat{\theta}^b_\mu(s) \sin\theta_\mu(s), \nonumber \\
    \theta^b_\mu(s) &\equiv aA^b_\mu(s), \label{eq:Landau-A}
\end{align}
where $\theta_\mu(s) \equiv \sqrt{\theta^b_\mu(s)\theta^b_\mu(s)}$ and $\hat{\theta}^b_\mu(s) \equiv \theta^b_\mu(s)/\theta_\mu(s)$.

We then perform the four-dimensional Fourier transformation of $A_\mu(s)$ to obtain its Fourier component,
\begin{equation}
 \tilde{A}_\mu(p) = \frac{a^2}{\sqrt{N_s^3 N_\tau}} \sum_s A_\mu(s)\, e^{i a p\cdot s}, 
    \qquad
    p_0 = \frac{2\pi n_0}{aN_\tau},\quad
    p_i = \frac{2\pi n_i}{aN_s},\label{eq:FT}
\end{equation}
where the summation runs over all lattice sites, and $n_0$ and $n_i$ are integers in the ranges $-N_\tau/2 < n_0 \le N_\tau/2$ and $-N_s/2 < n_i \le N_s/2$, respectively.
The Fourier transformation is implemented using the FFTW interface provided by Intel MKL.

Finally, we comment on the Gribov-copy ambiguity.
The functional~\eqref{eq:LGF_lat} generally has multiple local maxima on a given gauge orbit.
Namely, the gauge-fixed configuration depends on which maximum the iteration converges to.
In the present analysis, we perform a single gauge-fixing attempt for each configuration with a single initial seed, and use the first Gribov copy found.
This prescription is the same as in Ref.~\cite{Boz:2018crd}, although the gauge-fixing algorithm is different.
It corresponds to averaging over the Gribov copies in the first Gribov region with equal weight~\cite{Maas:2011se}.

\section{Lattice setup}
\label{sec:lat_setup}
\subsection{Lattice action}
\label{subsec:lat_action}
We use the gauge configurations generated in a series of our studies~\cite{Iida:2019rah, Iida:2020emi, Iida:2022hyy, Ishiguro:2021yxr, Iida:2024irv}.
Furthermore, we newly generated configurations at two higher temperatures as explained in the next subsection.
Here, we briefly summarize the lattice formulation.
The details are given in Refs.~\cite{Iida:2019rah, Iida:2024irv}.

In our simulations, the gauge part of the action is the Iwasaki gauge action \cite{Iwasaki:1983iya}.
The lattice quark-action is based on the Wilson fermions, explicitly expressed by
\begin{equation}
S_F=\bar\psi_1\Delta(\mu_q)\psi_1+\bar\psi_2\Delta(\mu_q)\psi_2
  -J\bar\psi_1(C\gamma_5)\tau_2\bar\psi_2^T
  +J\psi_2^T(C\gamma_5)\tau_2\psi_1 ,
  \label{eq:source}
\end{equation}
where $\Delta(\mu_q)$ denotes the Wilson--Dirac operator including the density term, in which the chemical potential enters as the exponential factors $e^{\pm\mu_q}$ on the temporal hopping terms~\cite{Hasenfratz:1983ba}.
The diquark source parameter $j$ in the continuum action is included as $J=j\kappa$, where $\kappa$ denotes the hopping parameter coming from the normalization of the Wilson fermion on the lattice.

For ${\rm SU}(2)$ gauge fields, the link variable satisfies $U_\mu^\ast=\tau_2 U_\mu\tau_2$. The Dirac operator then obeys
\begin{equation}
  \Delta(\mu_q)^\ast=\tau_2(C\gamma_5)\Delta(\mu_q)(C\gamma_5)^{-1}\tau_2 ,
  \label{eq:pseudoreal}
\end{equation}
and hence $\det\Delta(\mu_q)$ is real. 
Furthermore, the fermion determinant of Eq.~\eqref{eq:source} is positive if we consider two degenerate masses for flavors.
These properties allow even-flavor dense QC$_2$D to be simulated by standard Monte Carlo methods.

This theory undergoes a superfluid phase transition at low temperature around $\mu_q\simeq M_\pi/2$~\cite{Kogut:2001na, Hands:2006ve, Cotter:2012mb, Braguta:2016cpw, Iida:2019rah, Boz:2019enj, Astrakhantsev:2020tdl, Iida:2024irv}, where $M_\pi$ denotes the mass of the pion (pseudo-scalar meson in QC$_2$D) at $\mu_q=0$.
At this onset, the scalar diquark, which is the Nambu--Goldstone boson of the spontaneously broken U(1)$_B$, becomes massless.
Correspondingly, zero eigenvalues of the Wilson--Dirac operator emerge, and the simulation becomes numerically unstable~\cite{Muroya:2000qp, Muroya:2002jj}.
The diquark source term in Eq.~\eqref{eq:source} plays two roles.
Technically, it lifts the eigenvalues of the Wilson--Dirac operator and stabilizes the simulation.
Physically, it explicitly breaks U(1)$_B$, which is necessary to study the spontaneous breaking through the diquark condensate in finite volume.
We measure physical observables at $j\neq0$ and then take the $j \to 0$ limit.
Since the source term couples $\psi$ to $\psi$ and $\bar\psi$ to $\bar\psi$, the fermion action is rewritten with an extended matrix, and Rational Hybrid Monte Carlo is used to take its square root for the two-flavor theory.

\subsection{Simulation parameters}
\label{subsec:params}
We use the gauge configurations generated by the above lattice action with the parameters $\beta=0.800$ and $\kappa=0.159$.
The pion mass measured with these parameters at $\mu_q=0$ on the $N_s^3\times N_\tau=32^4$ lattice is $aM_\pi = 0.620(1)$ ($M_\pi \simeq 738~\mathrm{MeV}$)~\cite{Iida:2026dmw}.

In this work, the spatial lattice size is fixed to $N_s=32$, while the temporal extent is varied as $N_\tau=10$, $12$, and $32$.
Based on the relative scale setting from the gradient-flow scale $w_0$ and the pseudocritical temperature for the chiral phase transition at $\mu_q=0$~\cite{Iida:2020emi}, we set the physical scale by identifying the pseudocritical temperature observed at $\beta=0.95$ and $N_\tau=10$ with $T_c=200~{\rm MeV}$. 
With this scale setting, the temporal extensions $N_\tau=10$, $12$, and $32$ at $\beta=0.800$ correspond to temperatures of approximately $T=124$, $103$, and $39~{\rm MeV}$, respectively.
The chemical potential is varied in the range $0 \le a\mu_q \le 0.75$ with the interval $\Delta a\mu_q \approx 0.05$, which corresponds to $0 \le \mu_q/M_\pi \le 1.2$.
At each parameter set, we generate $O(100)$ configurations separated by $5$--$20$ HMC trajectories.
Statistical errors are estimated by the jackknife method with $10$ bins.

The phase diagram in the low-temperature region has been investigated on $N_s^3 \times N_\tau= 16^4$ and $32^4$ lattices, corresponding roughly to $T=79$~MeV and $T=39$~MeV, respectively~\cite{Iida:2019rah,Iida:2024irv}.
These studies showed that, at both temperatures, the system undergoes a phase transition to the superfluid phase, where the diquark condensate develops a nonzero vacuum expectation value, at $\mu_c/M_{\pi}\simeq 0.5$, as predicted by chiral perturbation theory (ChPT)~\cite{Kogut:2000ek}.
In particular, on the larger $32^4$ lattice, the critical chemical potential was determined to be $\mu_c/M_{\pi}\simeq 0.47$ ($a\mu_c \simeq 0.29$).
At higher density, where asymptotic freedom suggests that a free-quark picture should gradually become more appropriate and BCS-like behavior is expected, the behavior of the (net) quark number density indicates the occurrence of a BEC--BCS crossover around $\mu_q/M_{\pi}\simeq 0.73$.
Note that both $\mu_c$ and the location of the BEC--BCS crossover are almost the same at these two temperatures.

For the two lower-temperature regimes, $N_\tau=32$ and $12$, corresponding to $T= 39$ MeV and $103$ MeV, respectively, gauge configuration generation without the diquark source term became unstable for $\mu_q/M_\pi \gtrsim 0.5$ ($a\mu_q \gtrsim 0.30$).
Namely, the Metropolis test is never accepted even with a tiny HMC step $O(10^{-3})$.
We therefore introduced a finite diquark source $j$ in this region. 
At each value of $a\mu_q$, simulations were carried out at three source strengths, $aj=0.010$, $0.015$, and $0.020$, and physical observables were obtained by extrapolating to the $j\to0$ limit.

The phase diagrams at $N_\tau=12$ and $10$ have not yet been determined.
Nevertheless, the behavior of the configuration generation gives some information.
At $N_\tau=10$, the simulations without the diquark source were stable in the whole range of $\mu_q$.
This implies that no zero eigenvalue of the Wilson--Dirac operator associated with the massless scalar diquark emerges, namely, the system is not in the superfluid phase in the whole range of $\mu_q$.
This is consistent with our previous study on the $32^3\times8$ lattice ($T\simeq155$~MeV) with the same lattice parameters, where the superfluid phase did not appear and the system was in the QGP phase at nonzero $\mu_q$~\cite{Iida:2019rah}, although $\mu_q$ was taken only roughly there.
At $N_\tau=12$, on the other hand, the instability appeared at the same $\mu_q$ as at $N_\tau=32$, as mentioned above.
Hence, the transition to the superfluid phase is expected to occur at almost the same $\mu_c/M_\pi$.
This is consistent with the observation above that $\mu_c/M_\pi$ is almost the same at $T\simeq79$ and $39$~MeV.
However, as discussed later, it is not clear whether confinement remains and whether the BEC--BCS crossover exists in the superfluid phase at $N_\tau=12$.

In the following, we therefore use the boundaries determined at $N_\tau=32$ only as labels of the ranges of $\mu_q$, not as the phases.
We refer to $0 \le \mu_q/M_\pi < 0.47$, $0.47 \le \mu_q/M_\pi < 0.73$ and $0.73 \le \mu_q/M_\pi$ as Region-I, Region-II and Region-III, respectively.
The values of $\mu_q$ at the boundaries are denoted by $\mu_{\rm I\text{-}II}$ and $\mu_{\rm II\text{-}III}$.

Finally, we describe the setup of the Landau gauge fixing explained in Sec.~\ref{sec:gluon}.
The gauge fixing is performed by iteratively maximizing the functional~\eqref{eq:LGF_lat} with the over-relaxation algorithm~\cite{Mandula:1990vs}, where the local gauge transformation at each site is over-relaxed by a parameter $\omega_{\rm OR}=1.7$ and the odd and even sites are updated alternately.
As a convergence criterion, we monitor the lattice Landau gauge condition averaged over the volume,
\begin{align}
    \label{eq:LGF_criterion}
    \theta &\equiv \frac{1}{V}\sum_s \sum_{b} \left[ \Delta^b(s) \right]^2 , \nonumber \\
    i\Delta^b(s)\,\tau^b &\equiv \sum_\mu \left\{ U_\mu(s-\hat\mu) + U^\dagger_\mu(s) \right\}
    - \frac{1}{2}\mathrm{Tr}\sum_\mu \left\{ U_\mu(s-\hat\mu) + U^\dagger_\mu(s) \right\},
\end{align}
where $V=N_s^3N_\tau$ is the lattice volume.
Note that $\Delta^b(s)$ is nothing but the gradient of $R_L$ with respect to the local gauge transformation at $s$, Eq.~\eqref{eq:delta_R}.
For smooth fields, $\theta$ reduces to 
$\theta \simeq a^4 \frac{1}{V}\sum_s\sum_b\left[\partial_\mu^B A_\mu^b(s)\right]^2$.
We stop the iteration when $\theta<10^{-12}$ is reached or the number of iterations reaches 3000.~\footnote{The gauge field defined by Eq.~\eqref{eq:Landau-A} differs at $O(a^2)$ from the one that is made exactly transverse by the maximization of Eq.~\eqref{eq:LGF_lat}. We have numerically confirmed that the measured propagators are transverse within a relative accuracy of $10^{-3}$, which is smaller than the statistical errors.}

\section{Numerical results}
\label{sec:results}
In this section, we present the numerical results for the gluon screening masses and gluon propagator.
We examine their dependence on the chemical potential at three temperatures, $N_\tau = 10$, $12$, and $32$.


\subsection{Screening masses}
\label{subsec:mass_chem}
We first show the zero-momentum values of the gluon propagators, Eqs.~\eqref{eq:DT_soft} and \eqref{eq:DL_soft}, namely, the magnetic ($M_T$) and electric ($M_L$) screening masses, defined in Eq.~\eqref{eq:screening_mass_TL}.

\begin{figure}[h]
\centering
    \includegraphics[scale=0.75]{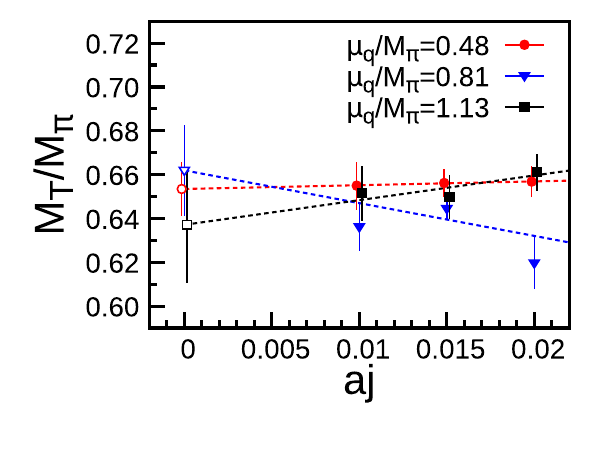}
    \includegraphics[scale=0.75]{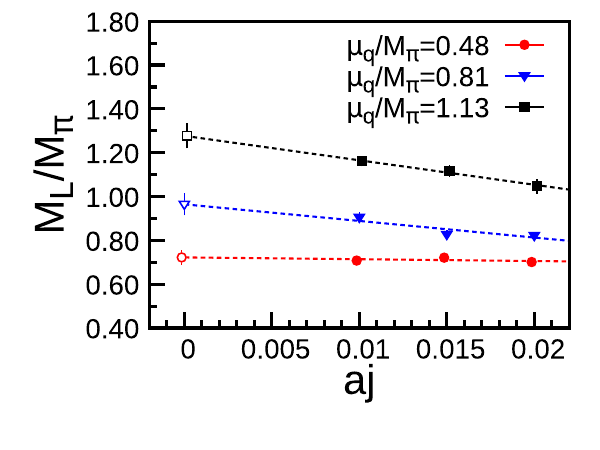}
\caption{
Linear extrapolation $j\to0$ of the screening masses at $N_\tau=12$. The left (right) panel shows the extrapolation of the magnetic (electric) screening mass normalized by the pion mass, $M_T/M_\pi$ ($M_L/M_\pi$).
In both panels, red-circle, blue-triangle and black-square correspond to $\mu_q/M_\pi=0.48, 0.81$ and $1.13$, respectively.}
\label{fig:Extrap_Mass_12}
\end{figure}

For the two lower temperatures, $N_\tau = 32$ and $12$, the simulations in the high-density region ($\mu_q/M_\pi \ge 0.48$) are performed with three nonzero values of the diquark source $j$, as explained in Sec.~\ref{subsec:params}.
To obtain the screening masses in the $j \to 0$ limit, we perform linear extrapolations in $j$ at each fixed $\mu_q$ as shown in Fig.~\ref{fig:Extrap_Mass_12}.
Here, we show three typical values of the chemical potential.
The first one, $\mu_q/M_\pi=0.48$ ($a\mu_q=0.30$), is slightly above $\mu_{\rm I\text{-}II}$.
The second one, $\mu_q/M_\pi=0.81$ ($a\mu_q=0.50$), is just above $\mu_{\rm II\text{-}III}$, and the third one, $\mu_q/M_\pi=1.13$ ($a\mu_q=0.70$), is deep inside Region-III.
We can see that all the data are well described by a linear function of $j$.
The slope for $M_T$ is almost zero (left panel), while that for $M_L$ becomes steeper as $\mu_q$ increases (right panel).
The same extrapolation procedure is applied to the data at $N_\tau=32$.

\begin{figure}[h]
\centering
 \includegraphics[scale=0.8]{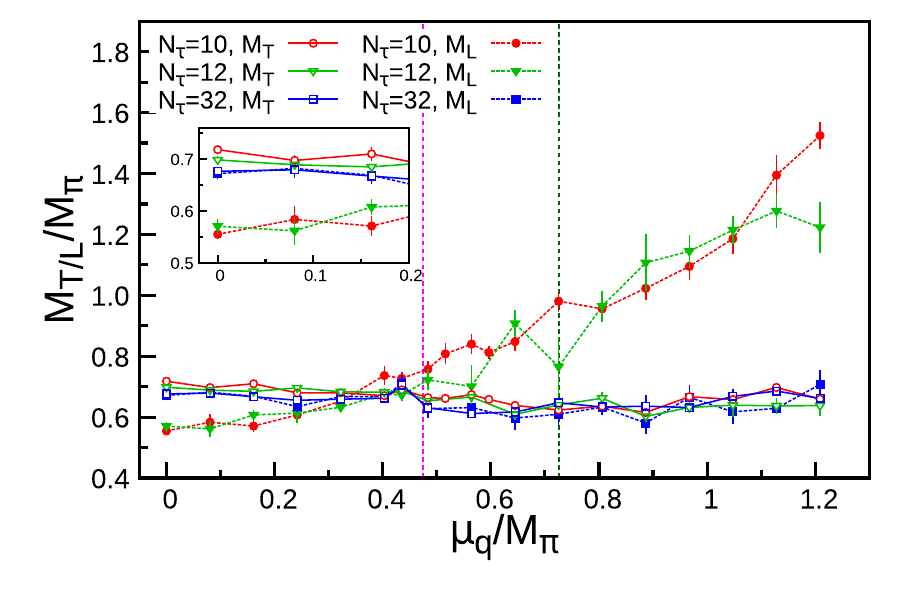}
    \caption{Chemical potential dependence of the gluon screening masses in the $j\to0$ limit.
Open (filled) symbols represent the magnetic (electric) screening masses normalized by the pion mass, $M_T/M_\pi$ ($M_L/M_\pi$).
Red-circle, green-triangle and blue-square correspond to $N_\tau=10$, $12$ and $32$, respectively.
The vertical dotted lines indicate $\mu_{\rm I\text{-}II}$ at $\mu_q/M_\pi\simeq0.47$ (magenta) and $\mu_{\rm II\text{-}III}$ at $\mu_q/M_\pi\simeq0.73$ (green).
The inset shows the enlarged view of the low-density region, $\mu_q/M_\pi \le 0.2$.}
    \label{fig:chem_mass}
\end{figure}

Figure~\ref{fig:chem_mass} shows the summary plot of the screening masses in the $j\to0$ limit as a function of $\mu_q/M_\pi$.
Here, open and filled symbols denote the magnetic ($M_T$) and electric ($M_L$) screening masses, respectively.
There is an inset to magnify the low-density region, $\mu_q/M_\pi \le 0.2$.

Let us first focus on the results at $\mu_q=0$.
At the lowest temperature, $N_\tau=32$, $M_T$ and $M_L$ agree with each other within the error bars.
This indicates that the $O(4)$ symmetry is effectively restored.
As the temperature increases, $M_L$ decreases, while $M_T$ slightly increases.
Based on perturbation theory, the electric screening mass is expected to increase with temperature as the Debye mass, $m_D \propto gT$.
This holds in the QGP phase at $T>T_c$, where deconfinement occurs.
However, the observed temperature dependence is opposite to this analytical expectation.
Indeed, the lattice studies of pure SU(2) and SU(3) gauge theories have reported that, at $T<T_c$ at $\mu_q=0$, the electric screening mass decreases and the magnetic one slightly increases with temperature~\cite{Cucchieri:2007ta, Cucchieri:2010rqt, Silva:2013maa}.
Note that all of our simulations are performed below $T_c$, where the scale is set by $T_c=200$~MeV~\cite{Iida:2020emi}.
Therefore, this temperature dependence of the screening masses at $\mu_q=0$ is consistent with these previous studies, and gives supporting evidence that the system is still in the confined phase.

Next, let us see the $\mu_q$ dependence of the magnetic screening mass $M_T$ (open symbols).
At all three temperatures, $M_T$ stays almost constant, $M_T/M_\pi \simeq 0.6$--$0.7$, in the whole range of $\mu_q$.
Furthermore, the temperature dependence of $M_T$ is weak; the data at the three temperatures differ only by a few percent near $\mu_q=0$ and agree with each other within the error bars in Region-II and Region-III.
Thus, $M_T$ is insensitive to $\mu_q$, and its temperature dependence is much weaker than that of $M_L$.
In particular, no visible change is observed at the boundaries, $\mu_{\rm I\text{-}II}$ and $\mu_{\rm II\text{-}III}$.

We then turn to the $\mu_q$ dependence of the electric screening mass $M_L$ (filled symbols).
At the lowest temperature, $N_\tau=32$, $M_L$ is almost independent of $\mu_q$ in the whole range.
Although the system at $N_\tau=32$ undergoes the hadronic-superfluid phase transition at $\mu_{\rm I\text{-}II}$, no visible change of $M_L$ is observed at the transition.
In contrast, at the higher temperatures, $N_\tau=12$ and $10$, $M_L$ increases with $\mu_q$.
At $N_\tau=12$, the increase starts around $\mu_{\rm I\text{-}II}$, while at $N_\tau=10$, it starts at a slightly smaller $\mu_q$.
Furthermore, in Region-III, the data at $N_\tau=12$ and $10$ agree with each other within the error bars.
Namely, the temperature dependence of $M_L$ disappears at high density.
This behavior is consistent with the picture that the electric screening mass is governed by the chemical potential, $m_D \propto g\mu_q$, in the dense region.
In this region, $M_L/M_\pi$ exceeds unity and reaches $1.5$ at $\mu_q/M_\pi\simeq1.2$.
Note that $M_\pi$ here denotes the pion mass at $\mu_q=0$, and the pion becomes heavier at high density~\cite{Iida:2026dmw}.

It is worth noting the relative size of $M_T$ and $M_L$.
At $\mu_q=0$, $M_L$ is smaller than $M_T$ at $N_\tau=12$ and $10$ as seen in the inset of Fig.~\ref{fig:chem_mass}.
As $\mu_q$ increases, $M_L$ catches up with and exceeds $M_T$ around $\mu_{\rm I\text{-}II}$.
This reversal of the ordering is also seen in the gluon propagators themselves, as shown in the next subsection.

\subsection{Gluon propagator}
\label{subsec:prop_dens}
We next investigate the spatial momentum dependence of the transverse and longitudinal gluon propagators at zero Matsubara frequency, namely $D_T(0,\vec{p})$ and $D_L(0,\vec{p})$.
As in the analysis of the screening masses, the data at $N_\tau=32$ and $12$ in the high-density region are linearly extrapolated to the $j \to 0$ limit at each fixed $\mu_q$ and $\vec{p}$.
In the following, all the data are those at $j=0$, either measured directly or obtained by the $j\to0$ extrapolation.

\begin{figure}[h]
\centering
    \includegraphics[scale=0.5]{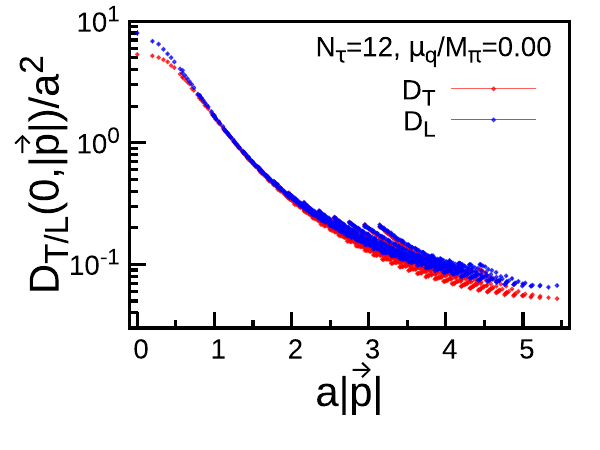}
    \includegraphics[scale=0.5]{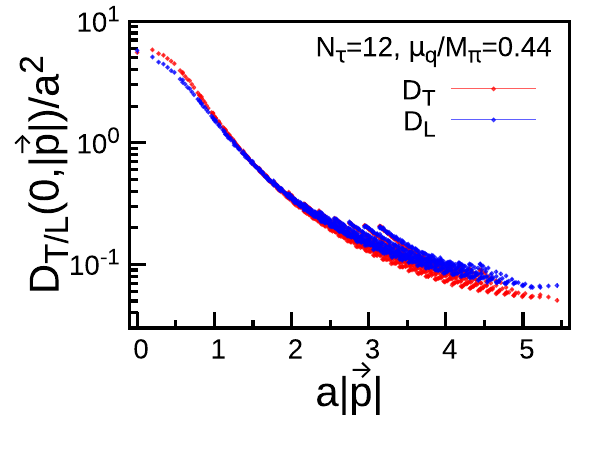}
    \includegraphics[scale=0.5]{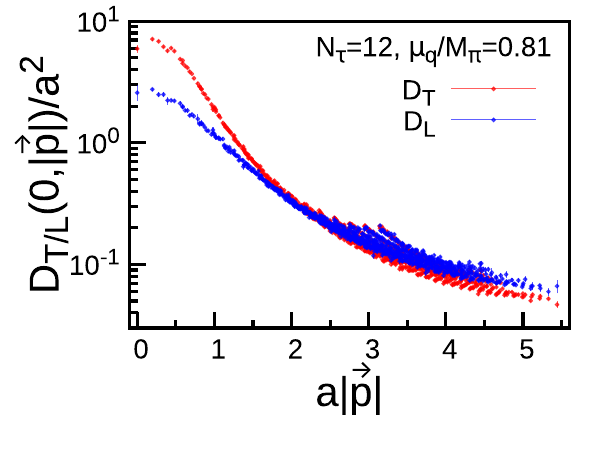}
\caption{Transverse and longitudinal gluon propagators, $D_T(0,|\vec{p}|)$ (red) and $D_L(0,|\vec{p}|)$ (blue), as a function of $a|\vec{p}|$ in the whole momentum range at $N_\tau=12$. The left, middle and right panels correspond to $\mu_q/M_\pi=0.00$, $0.44$ and $0.81$, respectively.}
\label{fig:Raw-DT-DL-Nt12-all-mom}
\end{figure}
Figure~\ref{fig:Raw-DT-DL-Nt12-all-mom} shows $D_T(0,|\vec{p}|)$ and $D_L(0,|\vec{p}|)$ as a function of $a|\vec{p}|$ in the whole momentum range, where the spatial momentum is given by $a|\vec{p}| = \frac{2\pi}{N_s}\sqrt{n_1^2+n_2^2+n_3^2}$ from Eq.~\eqref{eq:FT}.
Here, we take the data at $N_\tau=12$ with $\mu_q/M_\pi=0.00$, $0.44$ ($a\mu_q=0.27$) and $0.81$ ($a\mu_q=0.50$) as examples.
Note that the data with different $(n_1,n_2,n_3)$ but the same $|\vec{p}|$ are plotted separately at the same horizontal position.

In the large-momentum region, $a|\vec{p}| \gtrsim 1$--$2$, we find that $D_T$ and $D_L$ almost coincide with each other, and their $\mu_q$ dependence disappears.
This indicates that the medium effects are limited to the infrared region.
Also, the data with the same $|\vec{p}|$ but different $(n_1,n_2,n_3)$ scatter, which signals the breaking of the $O(3)$ symmetry on the lattice.
Namely, the lattice artifacts dominate in this region.
We have confirmed that the same features hold for the other $N_\tau$ and $\mu_q$.
Therefore, we focus on the infrared region, $a|\vec{p}| \le 1$, in the following.

\begin{figure}[h]
\centering
    \includegraphics[scale=0.5]{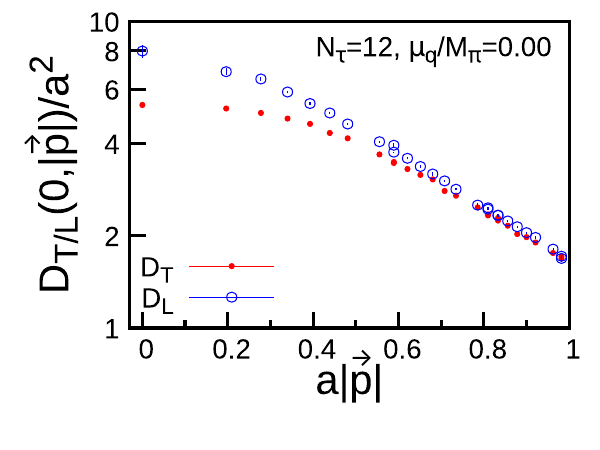}
    \includegraphics[scale=0.5]{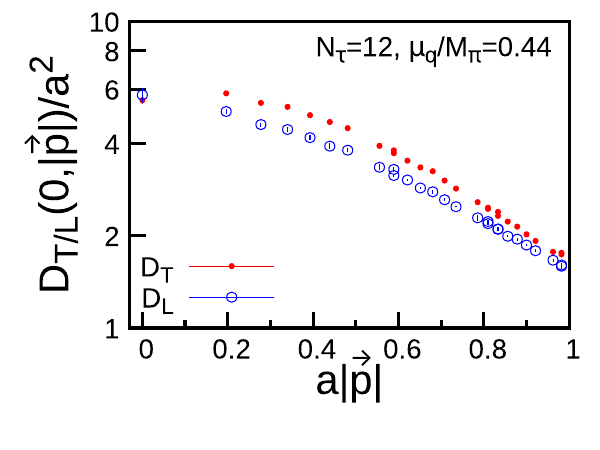}
    \includegraphics[scale=0.5]{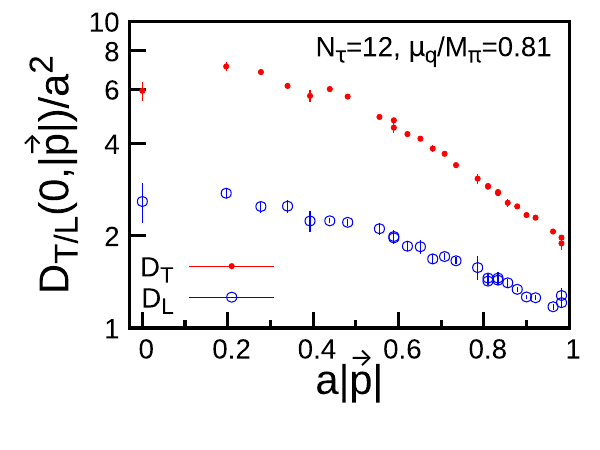}
\caption{Enlarged plot of Fig.~\ref{fig:Raw-DT-DL-Nt12-all-mom} in the infrared region, $a|\vec{p}| \le 1$. The left, middle and right panels correspond to $\mu_q/M_\pi=0.00$, $0.44$ and $0.81$, respectively.}
\label{fig:Raw-DT-DL-Nt12}
\end{figure}
Figure~\ref{fig:Raw-DT-DL-Nt12} is the enlarged plot of Fig.~\ref{fig:Raw-DT-DL-Nt12-all-mom} in the infrared region, $a|\vec{p}| \le 1$.
At $\mu_q=0$ (left panel), $D_T$ is smaller than $D_L$ at small momenta, and the two propagators approach each other toward $a|\vec{p}| \simeq 1$.
At $\mu_q/M_\pi=0.44$ (middle panel), just below $\mu_{\rm I\text{-}II}$, the ordering starts to change.
At $\vec{p}=0$, $D_T$ is still slightly smaller than $D_L$, while at nonzero momenta $D_T$ already exceeds $D_L$.
In the higher-density region, at $\mu_q/M_\pi=0.81$ (right panel), $D_T$ is larger than $D_L$ throughout this region.
This indicates that the reversal of the ordering between $D_T$ and $D_L$ starts from the nonzero momenta around $\mu_{\rm I\text{-}II}$, and then extends to $\vec{p}=0$ as $\mu_q$ increases.

\begin{figure}[h]
    \centering
     \includegraphics[scale=0.7]{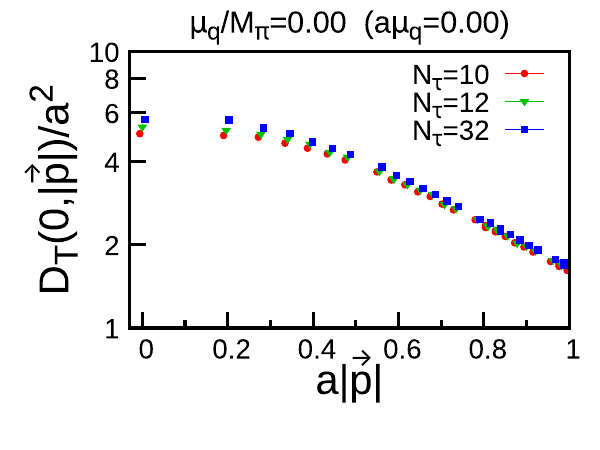}
     \includegraphics[scale=0.7]{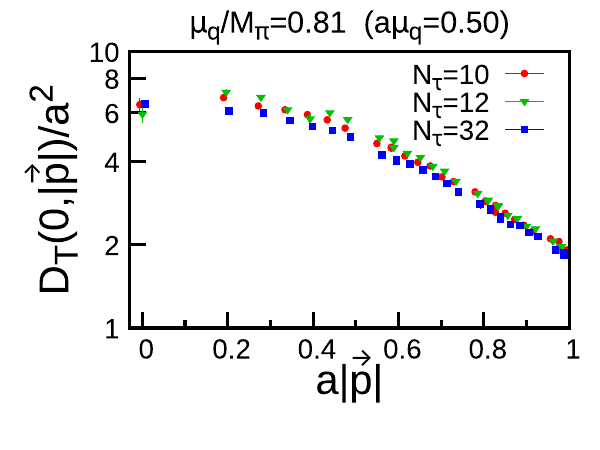}
    \caption{Temperature dependence of $D_T(0,|\vec{p}|)$ in the infrared region. The left and right panels correspond to $\mu_q/M_\pi=0.00$ and $0.81$, respectively. Red-circle, green-triangle and blue-square represent the data at $N_\tau=10$, $12$ and $32$, respectively.}\label{fig:DT_temperature}
\end{figure}
Next, let us see the temperature dependence of $D_T(0,|\vec{p}|)$.
The left and right panels in Fig.~\ref{fig:DT_temperature} show the data at $\mu_q/M_\pi=0.00$ and $0.81$, respectively.
At $\mu_q=0$, the data at the three $N_\tau$ agree with each other in the whole infrared region.
At $\mu_q/M_\pi=0.81$, the data at $\vec{p}=0$ still coincide with each other, but at nonzero momenta, $0 < a|\vec{p}|\lesssim 0.5$, the data at $N_\tau=12$ and $10$ lie above those at $N_\tau=32$.
Namely, a mild temperature dependence of $D_T$ appears at nonzero momenta in the dense region.

\begin{figure}[h]
    \centering
   \includegraphics[scale=0.5]{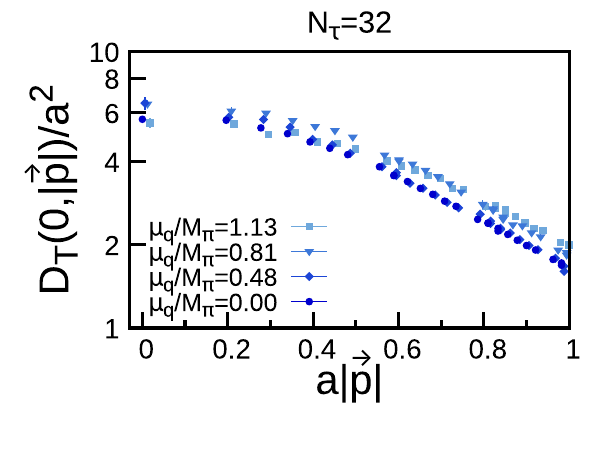}
    \includegraphics[scale=0.5]{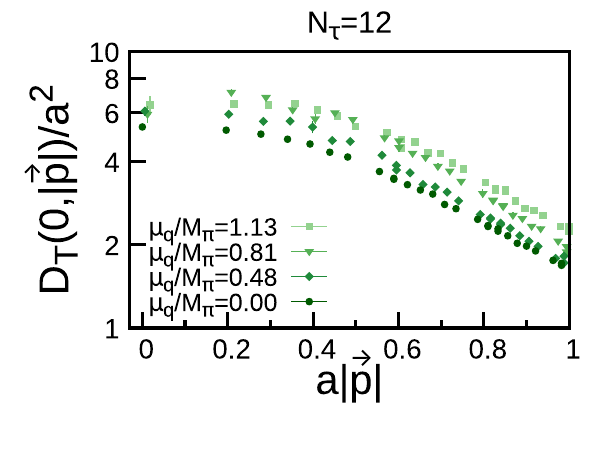}
    \includegraphics[scale=0.5]{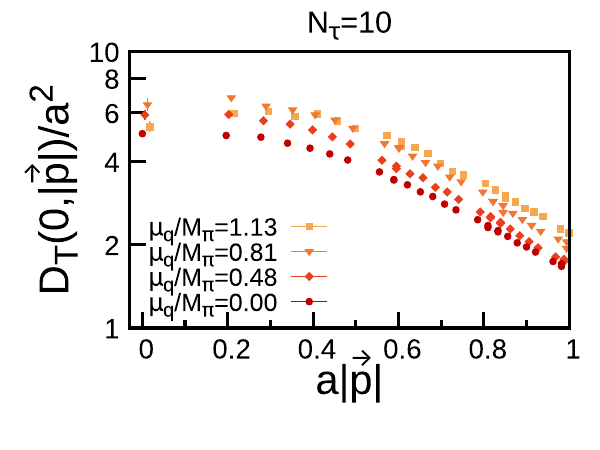}
    \caption{Chemical potential dependence of $D_T(0,|\vec{p}|)$ in the infrared region. The left, middle and right panels correspond to $N_\tau=32$, $12$ and $10$, respectively. In each panel, the color of the symbols changes from dark to light as $\mu_q$ increases, as shown in the legend.}
    \label{fig:DT_eachT}
\end{figure}
On the other hand, the $\mu_q$ dependence of $D_T(0,|\vec{p}|)$ at fixed temperatures is depicted in Fig.~\ref{fig:DT_eachT}.
The left, middle and right panels correspond to $N_\tau=32$, $12$ and $10$, respectively.
The data at $\mu_q/M_\pi=0.00$, $0.48$, $0.81$ and $1.13$ are compared in each panel.
At $N_\tau=32$, the $\mu_q$ dependence is not so large in the whole infrared region.
However, at $N_\tau=12$ and $10$, $D_T$ at $\vec{p}=0$ changes only slightly with $\mu_q$, while $D_T$ at nonzero momenta clearly increases with $\mu_q$.

\begin{figure}[h]
    \centering
    \includegraphics[scale=0.7]{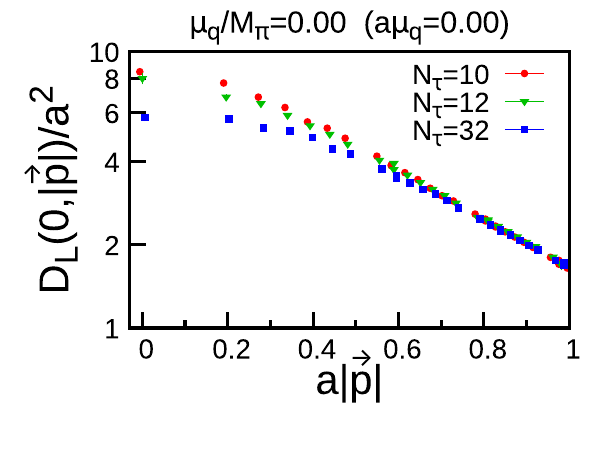}
     \includegraphics[scale=0.7]{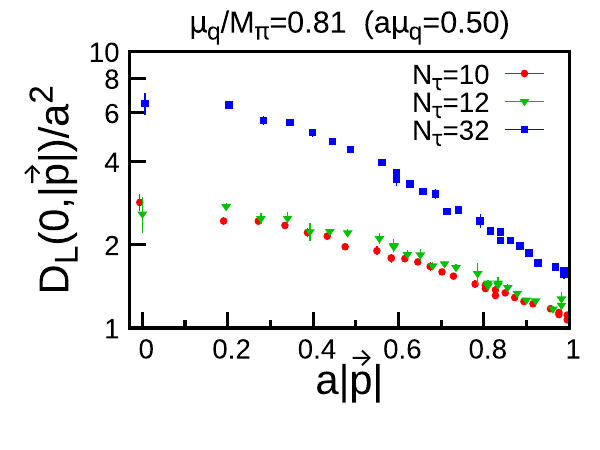}
    \caption{Temperature dependence of $D_L(0,|\vec{p}|)$ in the infrared region. The panels and symbols are the same as in Fig.~\ref{fig:DT_temperature}.}
    \label{fig:DL_temperature}
\end{figure}
Let us carry out the same analysis for $D_L(0,|\vec{p}|)$.
Figure~\ref{fig:DL_temperature} shows the temperature dependence of $D_L(0,|\vec{p}|)$.
In contrast to $D_T$, here $D_L$ exhibits a clear temperature dependence.
At $\mu_q=0$, the data at $N_\tau=12$ and $10$ lie above those at $N_\tau=32$ at small momenta, $a|\vec{p}| \lesssim 0.5$, while the three data sets merge at larger momenta.
On the other hand, the ordering is reversed at $\mu_q/M_\pi=0.81$.
The data at $N_\tau=32$ are about twice as large as those at $N_\tau=12$ and $10$.
Furthermore, the data at $N_\tau=12$ and $10$ almost completely agree with each other even at $\vec{p} \ne 0$.
Thus, at high temperature and high density, the $\mu_q$ dependence is more relevant than the $T$ dependence.

\begin{figure}[h] 
\centering
   \includegraphics[scale=0.5]{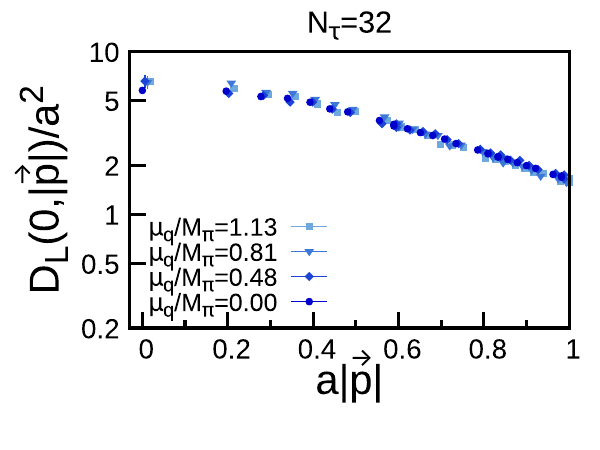}
    \includegraphics[scale=0.5]{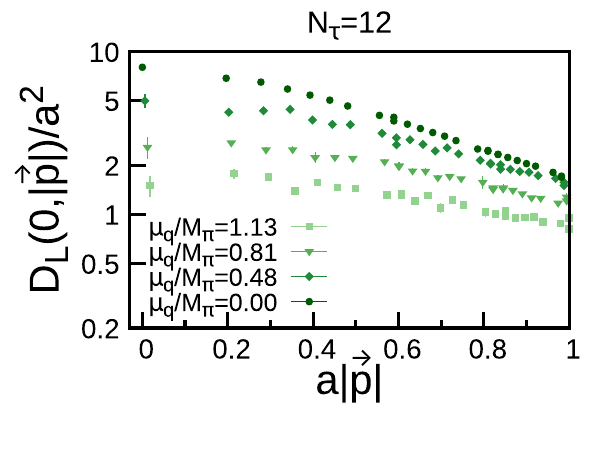}
    \includegraphics[scale=0.5]{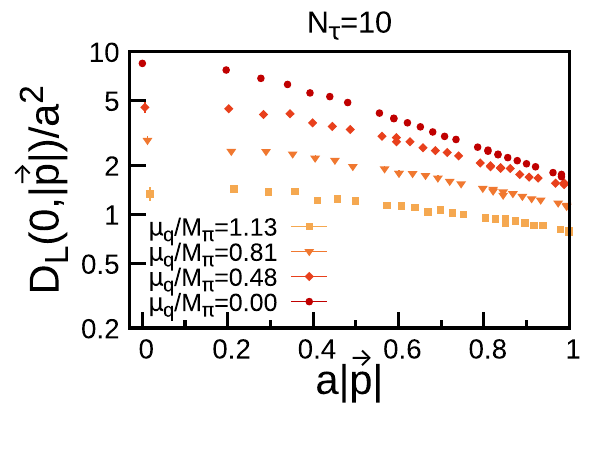} 
    \caption{Chemical potential dependence of $D_L(0,|\vec{p}|)$ in the infrared region. The panels and symbols are the same as in Fig.~\ref{fig:DT_eachT}.}
    \label{fig:DL_eachT}
\end{figure}
Finally, we look at the $\mu_q$ dependence of $D_L(0,|\vec{p}|)$ at fixed temperatures.
In Fig.~\ref{fig:DL_eachT}, at $N_\tau=32$, the $\mu_q$ dependence is almost invisible in the whole infrared region, as in the case of $D_T$.
At $N_\tau=12$ and $10$, on the other hand, $D_L$ monotonically decreases with $\mu_q$.
This $\mu_q$ dependence is much stronger than that of $D_T$, and its direction is opposite.
At both temperatures, $D_L$ at $\vec{p}=0$ decreases by about a factor of five from $\mu_q/M_\pi=0.00$ to $1.13$.

The decrease of $D_L$ with $\mu_q$ at $N_\tau=12$ and $10$ can be naturally understood as the Debye screening by the quark Fermi sea, whose screening mass is $m_D \propto g\mu_q$ at the leading order.
On the other hand, the static magnetic sector is not screened at the leading order of perturbation theory~\cite{Kapusta:2007xjq}, so that $D_T$ is expected to be independent of $\mu_q$. At nonzero momenta, it was predicted that $D_T$ is enhanced which would be in line with the present results~\cite{Suenaga:2019jjv, Kojo:2021knn, Kurebayashi:2025fcw}. In order to delineate $T$ and $\mu_q$ dependencies of this paramagnetic enhancement and to give an insight into the tiny $\mu_q$ dependency of the magnetic screening mass observed in the present simulation, more detailed theoretical analyses incorporating nonperturbative effects are desired. 


\section{Summary and discussion}
\label{sec:discussion}
In this paper, we have investigated the gluon propagators and the gluon screening masses in dense QC$_2$D using lattice simulations.
We have systematically studied their $\mu_q$ dependence at three temperatures, $N_\tau=32$, $12$ and $10$ ($T\simeq39$, $103$ and $124$~MeV), in the range $0 \le \mu_q/M_\pi \le 1.2$.

Several new findings have been obtained.
First, at $\mu_q=0$, the electric screening mass $M_L$ decreases and the magnetic one $M_T$ slightly increases with temperature.
This temperature dependence is consistent with those in pure SU(2) and SU(3) gauge theories below $T_c$.
It indicates that all of our simulations are in the confined phase at $\mu_q=0$.
Secondly, $M_T$ is insensitive to $\mu_q$ at all three temperatures, and its temperature dependence is much weaker than that of $M_L$.
Thirdly, $M_L$ is almost independent of $\mu_q$ at $N_\tau=32$, while it increases with $\mu_q$ at $N_\tau=12$ and $10$.
At the higher temperatures, the increase of $M_L$ starts around $\mu_{\rm I\text{-}II}$, and $M_L$ exceeds $M_T$ in Region-II and Region-III.
Finally, the $\mu_q$ dependences of the propagators $D_T$ and $D_L$ are opposite to each other at $N_\tau=12$ and $10$.
Namely, $D_L$ strongly decreases with $\mu_q$ in the whole infrared region, while $D_T$ mildly increases at nonzero momenta.
As a result, the ordering of $D_T$ and $D_L$ (also $M_T$ and $M_L$) is reversed as $\mu_q$ increases.

Now, let us revisit the previous lattice studies of the gluon propagators in dense QC$_2$D.
In Ref.~\cite{Boz:2018crd}, the gluon propagators and the screening masses were measured in a wide range of $\mu_q$ at low temperature, $T\simeq44$~MeV.
No substantial $\mu_q$ dependence of the gauge sector was found in this temperature region.
Namely, both $M_T$ and $M_L$ stay almost constant for $\mu_q \lesssim 0.6$~GeV, as shown in Fig.~10 of this reference.
On the other hand, Refs.~\cite{Bornyakov:2019jfz, Bornyakov:2020kyz} studied the gluon propagators on a $32^4$ lattice with $a\simeq0.044$~fm.
Note that this lattice corresponds to $T\simeq140$~MeV, although it was regarded as zero temperature in these references.
There, the electric screening mass increases with $\mu_q$, while the magnetic one remains unchanged.
Correspondingly, $D_L(0,|\vec{p}|)$ decreases with $\mu_q$, whereas $D_T(0,|\vec{p}|)$ is insensitive to it.
It was pointed out in these references that this observation does not agree with the earlier findings in Ref.~\cite{Boz:2018crd}.
However, the origin of the disagreement was not discussed there.
Our systematic study provides a natural explanation for this discrepancy.
As summarized above, both $M_T$ and $M_L$ are almost independent of $\mu_q$ at $N_\tau=32$ ($T\simeq39$~MeV), as in Ref.~\cite{Boz:2018crd}.
At $N_\tau=12$ and $10$ ($T\simeq103$ and $124$~MeV), in contrast, $M_L$ increases with $\mu_q$ while $M_T$ is unaffected, which coincides with the results of Refs.~\cite{Bornyakov:2019jfz, Bornyakov:2020kyz}.
Therefore, the contradiction between the two previous studies is understood as a finite-temperature effect.

Then, what separates these two behaviors?
We expect that our three temperatures are in different phases in the high-density region.
In our lattice setup, at $N_\tau=32$, it has been confirmed from the Wilson loop that confinement remains at high density~\cite{Ishiguro:2021yxr}.
On the other hand, at $N_\tau=12$ and $10$, we have not yet investigated the quantities which characterize the phases, such as the Wilson loop.
Nevertheless, the following observations lead us to infer that deconfinement occurs in their high-density regions.
First, as discussed in Sec.~\ref{subsec:params}, the high-density region at $N_\tau=10$ is not in the superfluid phase.
Since the 't Hooft anomaly matching argument predicts that the superfluid transition temperature is equal to or higher than $T_d$, at least in the massless case~\cite{Furusawa:2020qdz}, this region is expected to be in the QGP phase, namely, the deconfined phase.
Next, at $N_\tau=12$, Region-II and Region-III are expected to be still in the superfluid phase since we observed the numerical instability without the diquark source term ($j$) when we generated the configurations.
However, we observed that the Polyakov loop\footnote{Note that the Polyakov loop suffers from large lattice artifacts at high density, and it has been recognized in recent years that it is not a good order parameter of confinement~\cite{Itou:2025vcy}.} measured during the configuration generation starts to grow around $\mu_{\rm I\text{-}II}$ at $N_\tau=12$.
This suggests that deconfinement occurs in the high-density region at $N_\tau=12$, even though it is in the superfluid phase.
Thus, at high density, our three temperatures correspond to the confined superfluid phase ($N_\tau=32$), the presumably deconfined superfluid phase ($N_\tau=12$) and the QGP phase ($N_\tau=10$).
In Fig.~\ref{fig:chem_mass}, $M_L$ is independent of $\mu_q$ in the first one, while it increases with $\mu_q$ in the latter two.
Moreover, at both $N_\tau=12$ and $10$, the value of $\mu_q$ where $M_L$ starts to increase nearly matches the one where the Polyakov loop starts to grow.
Therefore, whether $M_L$ increases or not seems to correspond to the presence or absence of confinement, not to that of the diquark condensate. Note also that the values of $M_L$ and $D_L(0,|\vec{p}|)$ in Region-III are almost the same between $N_\tau=12$ and $10$, so that the $\mu_q$ dependence is dominant over the $T$ dependence in this region.
This is consistent with the leading-order perturbation theory, which assumes deconfinement, where the Debye mass is dominated by the $\mu_q$ contribution for $\mu_q \gg T$~\cite{Kapusta:2007xjq}.

The correspondence between the $\mu_q$ dependence of $M_L$ and confinement is also expected from the effective models.
According to the model studies based on the massive Yang--Mills theory~\cite{Suenaga:2019jjv, Kojo:2021knn, Kurebayashi:2025fcw}, the screening at zero temperature is suppressed by the diquark gap.
At finite temperature, thermal quarks generate the Debye screening, but it is suppressed in the confined phase through the Polyakov loop.
Considering that the Polyakov loop is not a good order parameter at high density, we think that $M_L$ may provide a clue to investigate confinement in this region.

Furthermore, the above correspondence, namely that $M_L$ is independent of $\mu_q$ in the confined phase and increases in the deconfined one, also accounts for the results of the previous lattice studies.
Since the previous studies of the gluon propagators, the deconfinement temperature in the high-density region has been found to be $T_d\simeq100$~MeV, including the subsequent studies by Boz et al.~\cite{Boz:2019enj} and by the group of Bornyakov et al.~\cite{Begun:2022bxj, Kudrov:2025bis}.
It is now known that confinement remains below $T_d$ even at high density.
Accordingly, the simulations by Boz et al. at $T\simeq44$~MeV are in the confined phase, as in our $N_\tau=32$.
On the other hand, the $32^4$ lattice with $a\simeq0.044$~fm used by Bornyakov et al. ($T\simeq140$~MeV) is in a superfluid but deconfined phase~\cite{Bornyakov:2017txe, Astrakhantsev:2020tdl}, which is thought to be the same phase as our $N_\tau=12$.

We should note, however, that the lattice setups differ from each other.
The simulations in Ref.~\cite{Boz:2018crd} were performed with the unimproved Wilson gauge action and two flavors of unimproved Wilson quarks at $a\simeq0.186$ and $0.138$~fm.
On the other hand, Refs.~\cite{Bornyakov:2019jfz, Bornyakov:2020kyz} adopted the improved Symanzik gauge action and the rooted staggered quarks with a finer lattice spacing, $a\simeq0.044$~fm.
Our setup is also different from both of them, as described in Sec.~\ref{sec:lat_setup}.
Indeed, our $N_\tau=10$ ($T\simeq124$~MeV) is expected to be in the QGP phase, whereas the system studied in the works using the Symanzik action at $T\simeq140$~MeV~\cite{Astrakhantsev:2020tdl, Bornyakov:2019jfz, Bornyakov:2020kyz} is still in the superfluid phase, so that the order of the temperatures appears to be inverted.
This is probably because the physical scale is set by different definitions and the continuum limit is taken in neither study.
Thus, the comparison of the temperatures among different groups remains qualitative.
In addition, the gluon propagators and the screening masses remain to be renormalized in Ref.~\cite{Boz:2018crd} and in this work.
A quantitative comparison of the screening masses among these studies is therefore not possible at present.
Even so, the qualitative behavior, namely, whether $M_L$ increases with $\mu_q$ or not, is expected to be insensitive to these differences.
We conclude that the $\mu_q$ dependence of $M_L$ seems to be a good probe of confinement at high density, regardless of the presence or absence of the superfluidity.


%
%

\section*{Acknowledgment}
The authors would like to thank A. Tokutake for his assistance with launching the project.
K.~I.\ is supported by JSPS KAKENHI with Grant No.\ 23K25864. 
K.~I.\ and E.~I.\ are supported by JSPS KAKENHI with Grant Number 25K01001. 
The work of E.~I.\ is supported by 
JST SQAI with Grant Number JPMJPF2221,  
JST CREST with Grant Number JPMJCR24I3.  
E.~I.\ and D.~S.\ are supported by JSPS KAKENHI with Grant Number 23H05439. 
D.~S.\ is also supported by JSPS KAKENHI No.~25K17386. 
K.~T. is supported by JSPS KAKENHI Grant Number 25KJ1618. 
This work is also supported by Program for Promoting Researches on the Supercomputer ``Fugaku'' (Simulation for basic science: from fundamental laws of particles to creation of nuclei) and (Simulation for basic science: approaching the new quantum era), and Joint Institute for Computational Fundamental Science (JICFuS), Grant Number JPMXP1020230411. 
This work is supported by Center for Gravitational Physics and Quantum Information (CGPQI) at Yukawa Institute for Theoretical Physics.
The numerical simulation were carried out on HOKUSAI in RIKEN, Yukawa-21 in Yukawa Institute of Theoretical Physics and SQUID at Osaka University.
The authors used an AI assistant (Claude, Anthropic) to assist with the English writing and the organization of the manuscript.
The authors take full responsibility for all scientific content of this paper.



\bibliographystyle{ptephy}
\bibliography{2color.bib}

\end{document}